\documentclass[
    10pt,
    twocolumn,
    oneside,
    aps,
    pra,
    superscriptaddress,
    tightenlines,
    notitlepage,
    nofootinbib,
    floatfix
]{revtex4-2}

\usepackage[T2A]{fontenc}
\usepackage[utf8x]{inputenc}
\usepackage[english]{babel}

\usepackage{bm}

\usepackage{fancyhdr}

\usepackage{caption}
\usepackage{subcaption}

\usepackage[x11names]{xcolor}
\definecolor{darkred}  {rgb}{0.5,0,0}
\definecolor{darkblue} {rgb}{0,0,0.5}
\definecolor{darkgreen}{rgb}{0,0.5,0}

\usepackage{amssymb}
\usepackage{amsmath}
\usepackage{commath}
\usepackage{amsbsy}
\usepackage{amsfonts}
\usepackage{mathrsfs}
\usepackage{amsthm}
\usepackage{mathtools}

\usepackage{cuted}

\usepackage{minted}

\usepackage{tcolorbox}
\tcbuselibrary{breakable}

\usepackage{stmaryrd}
\usepackage{algorithm}
\usepackage{algpseudocode}
\usepackage{newverbs}

\usepackage{graphicx}
\graphicspath{{./images}}

\usepackage{tikz}
\usepackage{tikz-cd}
\usetikzlibrary{quantikz2}

\usepackage{hyperref}
\hypersetup{
  breaklinks = true,
  colorlinks = true,
  urlcolor = blue,
  linkcolor = darkblue,
  citecolor = darkgreen,
  filecolor = darkred
}

\DeclarePairedDelimiterX{\innerp}[2]{\langle}{\rangle}{#1, #2}
\DeclarePairedDelimiterX{\ketbra}[2]{\lvert}{\rvert}{#1 \delimsize\rangle\!\delimsize\langle #2}

\newcommand{\BigO}{\mathcal{O}}

\theoremstyle{plain}
\newtheorem{theorem}{Theorem}

\newtheorem{lemma}{Lemma}

\theoremstyle{definition}

\tcbset{
    code/.style={
        colframe=gray, 
        boxrule=1pt, 
        arc=2pt,      
        breakable,
    }
}

\tcbset{
    problem/.style={
        colframe=CadetBlue3, 
        colback=LightBlue1, 
        boxrule=1pt, 
        arc=0pt,      
    }
}



\begin{document}

\title{Investigation of the Energy Landscape of QAOA}

\author{Vladimir Yatsulevich}
\email{iatsulevich.vv@phystech.edu}
\affiliation{
    Moscow Independent Research Institute of Artificial Intelligence (MIRAI),
    Moscow, Russia, 117218
}

\author{Ivan Fomin}
\email{fomin.ii@phystech.edu}
\affiliation{
    Moscow Independent Research Institute of Artificial Intelligence (MIRAI),
    Moscow, Russia, 117218
}

\author{Viktor Lobachev}
\email{VLOB1969@yahoo.com}
\affiliation{
    Moscow Independent Research Institute of Artificial Intelligence (MIRAI),
    Moscow, Russia, 117218
}

\author{Sofia Urosova}
\email{urosova.sa@phystech.edu}
\affiliation{
    Moscow Independent Research Institute of Artificial Intelligence (MIRAI),
    Moscow, Russia, 117218
}

\author{Yaroslav Kholodov}
\email{ya.kholodov@innopolis.ru}
\affiliation{
    Moscow Independent Research Institute of Artificial Intelligence (MIRAI),
    Moscow, Russia, 117218
}
\affiliation{
    Laboratory of Quantum Computing,
    Innopolis University,
    Innopolis, Tatarstan Republic, Russia, 420500 
}

\begin{abstract}
    One of the most important areas of research in the field of quantum optimization is the finding of values for the variational parameters of the Quantum Approximation Optimization Aglorithm. In this work, we conducted an in‑depth study of the energy landscape of various variations of the QAOA algorithm. Specifically, we obtained explicit formulas for the energy landscape of the multilayer standard QAOA and the Grover ansatz. An algorithm for estimating the maximum oscillation frequency of the energy landscape was developed. An algorithm for finding the global minimum of the single‑layer QAOA is presented. Experiments were also conducted to determine the values of the variation parameters by repeatedly applying the developed algorithm for two and three layers.
\end{abstract}

\maketitle

\pagestyle{plain}


\section{Introduction}

One of the promising areas for the development of quantum technologies is solving discrete optimization problems. The main algorithm is the Quantum Approximate Optimization Algorithm (QAOA). The difficulty in using this algorithm lies in small details. In particular, the main challenge is to find optimal values of the variational parameters. Currently, there are a large number of algorithms for searching or initializing the initial values of the variational parameters. There are standard optimization methods: gradient and gradient-free \cite{fernandez2022study, pellow2024effect, dell2025quantum}. Gradient-free algorithms do not provide clear guarantees for arbitrary $p$. On the other hand, gradient algorithms face a problem known as the Barren plateau \cite{mcclean2018barren}. It is known that as the dimensionality of the problem increases, the average value of the derivative of the energy landscape decreases exponentially. That is, even for relatively small $n$ (on the order of several dozen), gradient methods simply stop working due to gradient blurring: the computational error becomes greater than the gradient value. In addition to gradient methods, there are recursive procedures for determining the optimal values of variational parameters  \cite{sack2023recursive, bae2024recursive} and methods based on machine learning approach \cite{jain2022graph, khairy2020learning}.

The goal of our research is to study the structure of the energy landscape of single- and multi-layer QAOA for standard and Grover ansatzes. As a result of studying the structure, it became clear that the energy landscape can be expanded into a Fourier series with a finite number of terms, and, taking into account the integer nature of the QUBO matrix, the number of terms turned out to be polynomial. Subsequently, an algorithm for estimating the maximum frequency of the energy landscape was developed, based on which an algorithm for determining the global minimum of a single layer of QAOA was created. Subsequently, the following iterative approach was tested: the global minimum was found on one layer, the found values of the variational parameters were recorded, and then the procedure was repeated for the second layer, and then for the third.

The structure of this work is as follows. Section 2 <<Preliminaries>> introduces the algorithm QAOA, its variations, and the QUBO model. Section 3 <<Energy landscape>> presents the theoretical results of the energy landscape study. Section 4 <<Quantum Classical Grid>> contains a description of the developed algorithms. Section 5 <<Experiments>> contains the experimental results. Section 6 <<Discussion>> describes the obtained results and promising directions for future research.

\section{Preliminaries}\label{methods}

In this study, let us consider binary unconstrained quadratic optimization (QUBO) problems only. Let $n$ be the dimension of the problem, $\mathbf{x} \in \{0, 1\}^n$ be a binary vector, and $Q$ be a symmetric QUBO matrix of dimension $n \times n$. The functional in QUBO form is defined by the following expression
\begin{equation}\label{eq:qubo_obj_func}
    f(\mathbf{x}) = \mathbf{x}^TQ\mathbf{x}.
\end{equation}
The optimization problem in the form of QUBO can be stated as 
\begin{equation*}
    \mathbf{x^*} = \underset{\mathbf{x} \in \{0, 1\}^n}{\text{argmin}}\  \mathbf{x}^T Q\mathbf{x}.
\end{equation*}

Max-Cut is one of the most important optimization problem in the QUBO form. In this work, weighted Max-Cut problem is considered. Let $G = (V, E)$ be undirected graph without negative weights. The problem is to partition the set of vertices into two disjoint subsets of vertices $V = V_1 \sqcup V_2$ so that the value
\begin{equation*}
    \sum_{i \in V_1, j \in V_2} w_{ij}
\end{equation*}
reaches its maximum.

The most studied algorithm for solving a problem in the form of QUBO on a gate architecture is QAOA \cite{farhi2014quantumapproximateoptimizationalgorithm}.
In the theory of variational algorithms, two types of Hamiltonians are introduced: cost and mixing (mixer). The cost Hamiltonian is designed to encode the functional (\ref{eq:qubo_obj_func}) that needs to be optimized.
\begin{equation}
    \hat{H}_C = \sum_{\mathbf{x} \in \{0, 1\}^n}f(\mathbf{x})\ket{\mathbf{x}}\bra{\mathbf{x}},
\end{equation}
where $\{\ket{\mathbf{x}}
|\ \mathbf{x} \in \{0, 1\}^n\}$~ — the standard computational basis. In the literature, two types of Hamiltonian mixer are usually considered: the standard one and Grover \cite{bartschi2020grover}.
The standard mixer is a sum of Pauli $X$ operators.
\begin{equation}\label{formula:standart_mixer}
    \hat{H}_M = \sum_{i = 1}^n X_i.
\end{equation}
The Grover mixer is a projector of the state $\ket{+}$:
\begin{equation}\label{formula:grover_mixer}
    \hat{H}_M = \ket{+}\bra{+}.
\end{equation}

Let us provide a brief description of the QAOA algorithm. The initial state of all qubits is $\ket{0}$. Then the Hadamard operator $H$ is applied to all qubits to put them into a superposition state.
\begin{equation*}
    \ket{+} = \frac{1}{\sqrt{2^n}}\sum_{\mathbf{x} \in \{0, 1\}^n} \ket{\mathbf{x}}.
\end{equation*}
Next, the operators 
\begin{equation*}
    U_M(\beta) = e^{-i\beta\hat{H}_M}, \ U_C(\gamma) = e^{-i\gamma\hat{H}_C},
\end{equation*}
are defined, where $\beta, \gamma$ are some variational parameters. Next, a certain number $p \in \mathbb{N}$ is fixed, and the vectors $\bm{\gamma} = (\gamma_1, \dots, \gamma_p)$ and $\bm{\beta} = (\beta_1, \dots, \beta_p)$ are determined. The final quantum circuit is
\begin{equation*}\label{eq:gamma_beta}
    \ket{ \bm{\beta}, \boldsymbol{\gamma}} = U_M(\beta_p)U_C( \gamma_p)\dots U_M(\beta_1)U_C(\gamma_1)\ket{+}.
\end{equation*}

The original paper states that as $p$ goes to infinity, 
such values $\bm{\gamma}$ and $\bm{\beta}$ exist that the expectation value of the observable $\hat{H}_C$ for the state $\ket{ \bm{\beta}, \boldsymbol{\gamma}}$ minimizes the value of \eqref{eq:qubo_obj_func}. It is worth noting that there are no analytical results for the Grover ansatz that would guarantee the convergence of the scheme to the solution of the original optimization problem. However, when solving certain problems, the Grover ansatz demonstrates better performance compared to the standard ansatz.

\section{Energy landscape}\label{results}

Let us consider the function $E_p(\bm{\beta}, \bm{\gamma})$, which corresponds to the mathematical expectation of the quantum observable $\hat{H}_C$ in the state $\ket{\bm{\beta}, \bm{\gamma}}$
\begin{equation*}
    E_p(\bm{\beta}, \bm{\gamma}) = \braket{\bm{\beta}, \boldsymbol{\gamma} \middle\vert{} \hat{H}_C}{\bm{\beta}, \boldsymbol{\gamma}}
\end{equation*}
The function is refer to as <<energy landscape>>.

Finding the global minimum of a multi-layered QAOA algorithm is a challenging task. Gradient algorithms, even with not very large $n$ (on the order of several dozen), face the problem of the Barren plateau \cite{mcclean2018barren} which is a gradient vanishing problem. Let $E(\boldsymbol{\theta})$~ be the energy landscape of some variational algorithm, $\boldsymbol{\theta} = (\theta_1, \dots, \theta_N)$~ be the vector of variational parameters. The following assessment is then valid:
\begin{equation*}
\text{Var}_{\boldsymbol{\theta}} \left(\frac{\partial E(\boldsymbol{\theta})}{\partial \theta_k}\right) \sim \BigO\left(2^{-n/2}\right).
\end{equation*}
Gradient-free algorithms cannot provide strict guarantees of optimality even with a single layer \cite{gleissner2024restricted}. The task within the framework of the study is to find patterns in the form of an energy landscape that would help determine the values of the variational parameters. 

\subsection{Generalized variational algorithm}

Consider a generalized parametrized quantum circuit
\begin{equation*}
    U(\boldsymbol{\beta}, \boldsymbol{\gamma}) = \prod_{j = 1}^p W_j(\beta_j)e^{-i\gamma_j \hat{H}_{C, j}},
\end{equation*}
where $W_j(\beta)$ is a unitary operator, $\hat{H}_{C,j}$ is the $j$-th cost Hamiltonian.
To describe the energy landscape, the elements of the matrix $U$ are used.

\begin{lemma}\label{fourier-1}
    The element of the $\mathbf{u}$-th row and $\mathbf{v}$-th column of matrix $U$ is given by the following Fourier series with a fixed value of $\boldsymbol{\beta}$
    \begin{equation*}
        U(\boldsymbol{\beta}, \boldsymbol{\gamma})^{\mathbf{u}}_\mathbf{v} = \sum_{\mathbf{s}_1, \dots, \mathbf{s}_p}\exp\left(-i\sum_{j = 1}^p E_{\mathbf{s}_j}^j\gamma_j\right)c_{\mathbf{S}}(\boldsymbol{\beta})^{\mathbf{u}}_{\mathbf{v}},
    \end{equation*}
    where $E^j_\mathbf{s}$ is the eigenvalue corresponding to the binary vector $\mathbf{s} \in \{0, 1\}^{2^n}$ of the $j$-th matrix $\hat{H}_{C, j}$, $\mathbf{S} = (\mathbf{s}_1, \dots, \mathbf{s}_p)$ and $c_{\mathbf{S}}(\boldsymbol{\beta})^{\mathbf{u}}_{\mathbf{v}}$ is the Fourier coefficient.
\end{lemma}
\begin{proof}
    The proof of this lemma is quite simple. First, we diagonalize all operators $\hat{H}_{C,j}$. Then, by directly multiplying the matrices, we find the explicit form of the matrix $U$. The detailed proof and the complete expansion can be found in Appendix \ref{appendix:A:general_fourier}.
\end{proof}
It is worth to note that only the upper boundary of the Fourier series spectrum 
\begin{equation*}
    \Omega = \{ E^j_{\mathbf{s}_j}\ | \ j \in \{1, \dots, p\}, \mathbf{s}_j \in \{0, 1\}^{2^n}\}
\end{equation*}
is of interest, while the amplitudes are useful only for demonstration purposes. Next, we consider the energy landscape for a multilayer QAOA with an arbitrary mixer.

\begin{theorem}\label{theorem:1:general-qaoa}
    The expansion of the energy landscape $E_p(\boldsymbol{\beta}, \boldsymbol{\gamma})$ of the $p$-layer QAOA algorithm with an arbitrary mixer  into a Fourier series with respect to the parameter $\boldsymbol{\gamma}$ for a fixed value of $\boldsymbol{\beta}$
     is given by the following expression:  \begin{equation} \label{formula:th1}
        \frac{1}{2^n} \sum_{\mathbf{S}, \mathbf{R}, \mathbf{q}} E_{\mathbf{q}} \exp \left(i \sum_{j = 1}^p (E_{\mathbf{s}_j} - E_{\mathbf{r}_j}) \gamma_j \right)  (c_{\mathbf{s}}(\boldsymbol{\beta})^{\mathbf{q}})^{*} c_{\mathbf{r}}(\boldsymbol{\beta})^{\mathbf{q}}.
    \end{equation}
\end{theorem}
\begin{proof}
    The proof of this Theorem is not significantly different from the proof of Lemma \ref{fourier-1}. To prove it, you need to explicitly write out the product of matrices. The full proof can be found in Appendix \ref{appendix:B:generalQAOA}.
\end{proof}

Based on the Theorem \ref{theorem:1:general-qaoa}, one can make an important conclusion: the Fourier spectrum of the energy landscape is bounded. This means that if the maximum frequency of the bounded spectrum is known, the landscape can be fully reconstructed using a finite set of points. In the general case, there will be an exponential number of coefficients in the expansion, but if $E_{\mathbf{s}} \in \mathbb{Z}$ and are bounded above by some constant $C$: $\forall \mathbf{s} \ |E_{\mathbf{s}}| < C$, then the number of coefficients in the expansion is linear in $C$.

\subsection{Standard QAOA}

Let us use the results of Theorem \ref{theorem:1:general-qaoa} for the standard QAOA ansatz, which uses an $X$-mixer (\ref{formula:standart_mixer}). By substituting the $X$-mixer into the expansion (\ref{formula:th1}) and expanding the landscape into a Fourier series in $\beta$, one can prove the following theorem.

\begin{theorem}
    Let $\mathcal{I} = (\mathbf{S}, \mathbf{R}, \mathbf{q}, \mathbf{U}, \mathbf{V})$ be a summation tuple; $\mathbf{S} = (\mathbf{s}_1, \dots, \mathbf{s}_p)$, $\mathbf{s}_j \in \{0, 1\}^{2^n}$; the matrices $\mathbf{R}, \mathbf{U}, \mathbf{V}$ are defined in a similar way; $\mathbf{q} \in \{0, 1\}^{2^n}$. The explicit formula for the energy landscape of the standard multilayer QAOA is as follows.
    \begin{align*}
        \begin{split}
            \sum_{\mathcal{I}}\exp\left( i\sum_{j = 1}^p \left( (E_{\mathbf{s}_j} - E_{\mathbf{r}_j})\gamma_j + (\lambda_{\mathbf{u}_j} - \lambda_{\mathbf{v}_j})\beta_j \right) \right)c_{\mathcal{I}},
        \end{split}
    \end{align*}
    where
    \begin{align*}
        \begin{split}
            c_{\mathcal{I}} &= \frac{E_{\mathbf{q}}}{2^{(2p + 1)n}}\\
            &(-1)^{\mathbf{q}\cdot (\mathbf{u}_p \oplus \mathbf{v}_p) + \sum_{j = 2}^p (\mathbf{s}_j \cdot (\mathbf{u}_j \oplus \mathbf{u}_{j - 1}) \oplus \mathbf{r}_j \cdot (\mathbf{v}_j \oplus \mathbf{v}_{j - 1})) \oplus \mathbf{s}_1 \cdot \mathbf{u}_1 \oplus \mathbf{r}_1 \cdot\mathbf{v}_1 }.
        \end{split}
    \end{align*}
\end{theorem}
\begin{proof}
    The detailed proof can be found in Appendix \ref{appendix:C:standartQAOA}.
\end{proof}

Based on the formula that has been derived, several conclusions can be drawn.
\begin{enumerate}
    \item The frequencies of the Fourier spectrum of the expansion in $\gamma$ are determined exclusively by the spectrum of the cost Hamiltonian $\hat{H}_C$.
    \item The frequencies of the Fourier spectrum of the expansion in $\beta$ are determined exclusively by the spectrum of the mixer Hamiltonian $\hat{H}_M$.
    \item The maximum oscillation frequency in terms of $\gamma$ will be limited by the value $E_{\max} - E_{\min}$
    \begin{equation}\label{nu_max}
        \nu^{\gamma}_{\max} \leqslant E_{\max} - E_{\min}.
    \end{equation}
    \item The maximum oscillation frequency in terms of $\beta$ will be limited by the doubled dimension of the problem, $2n$.
    \begin{equation}
        \nu^{\beta}_{\max} \leqslant 2n. 
    \end{equation}
\end{enumerate}
The observations made formed the basis for the developed algorithm, which will be presented in the next section.

It is important to consider a special case of the single-layer QAOA, namely the issue of periodicity with respect to $\gamma$. In the original paper \cite{farhi2014quantumapproximateoptimizationalgorithm}, for the Max-Cut problem, the period of the energy landscape with respect to $\gamma$ was $2\pi$. However, this is not necessarily the case for an arbitrary QUBO matrix. Let us formulate a sufficient condition.

\begin{theorem}
    If all elements of the QUBO matrix are integers, then
    \begin{equation}
        E(\beta^*, \gamma + 2\pi k) = E(\beta^*, \gamma),
    \end{equation}
    where $\beta^*$ is some fixed value, and $k \in \mathbb{Z}$.
\end{theorem}

It is worth noting that the condition is sufficient but not necessary. Appendix \ref{appendix:period} proves that for periodicity with a period of $2\pi$, it is necessary that $\mathbf{x}^TQ\mathbf{x} \in \mathbb{Z}$. Indeed, if all elements of the QUBO matrix are integers, then this statement holds. However, if there are non‑integer elements, this does not necessarily mean that the value of the functional will not be an integer. All elements of the QUBO matrix are integers. This means that the periodicity with respect to $\gamma$ at $2\pi$ will be preserved.

\begin{figure}[!h]
     \centering
     \begin{subfigure}[b]{0.23\textwidth}
         \centering
         \includegraphics[width=\textwidth]{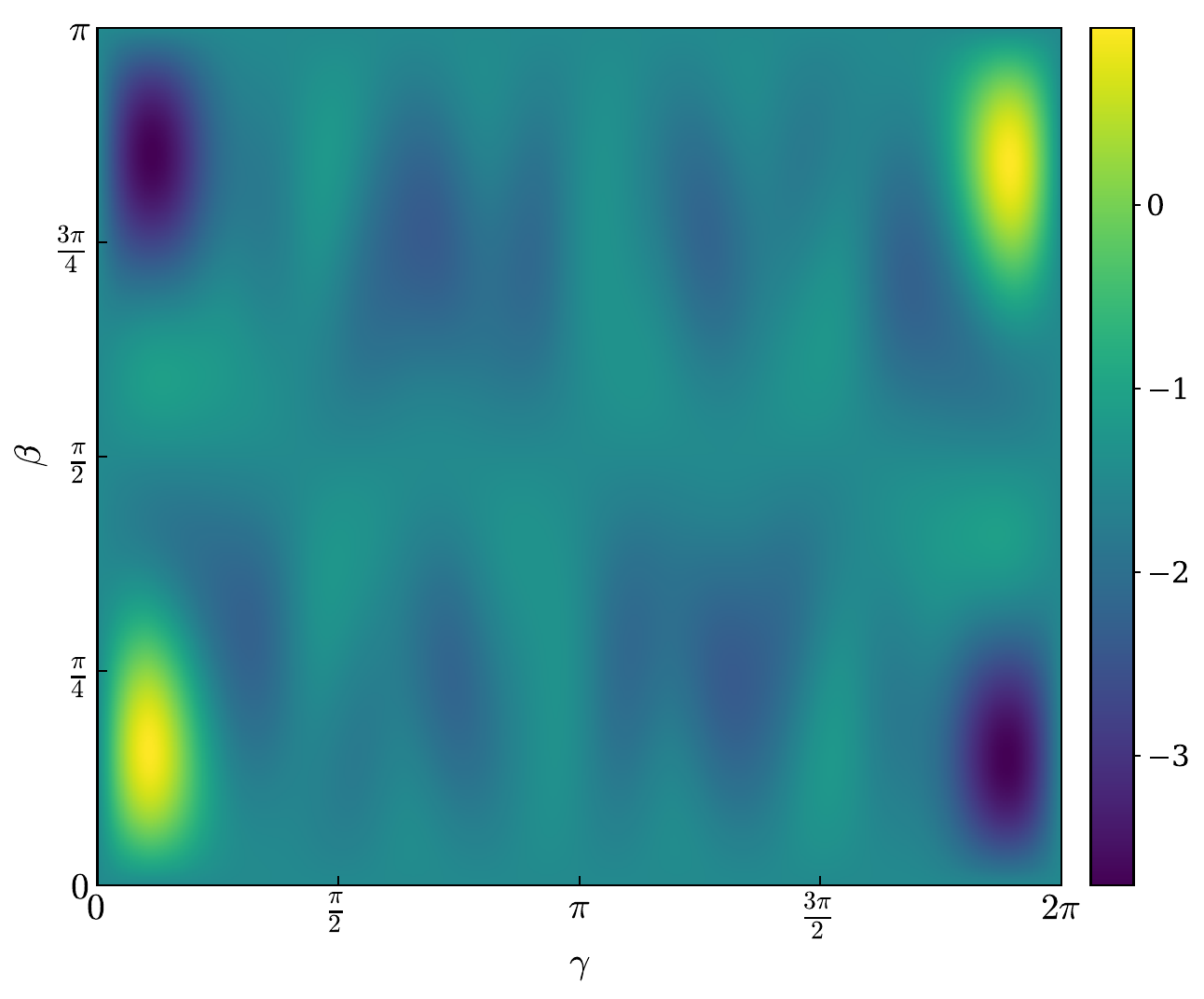}
         \caption{The energy landscape for a $3 \times 3$ QUBO matrix.}
         \label{fig:landscape_q3}
     \end{subfigure}
     \hfill
     \begin{subfigure}[b]{0.23\textwidth}
         \centering
         \includegraphics[width=\textwidth]{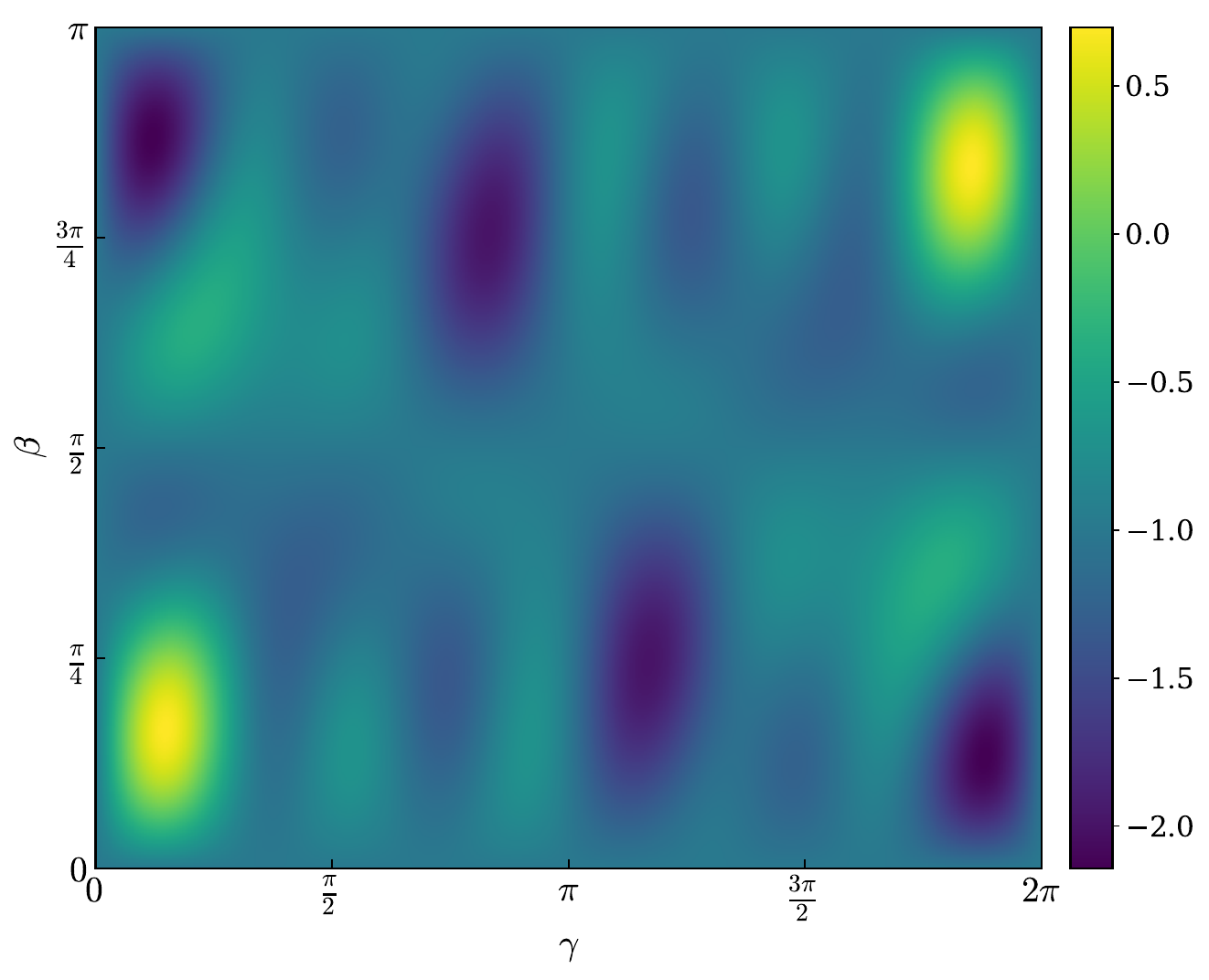}
         \caption{The energy landscape for a $4 \times 4$ QUBO matrix.}
         \label{fig:landscape_q4}
     \end{subfigure}
     \hfill
     \begin{subfigure}[b]{0.23\textwidth}
         \centering
         \includegraphics[width=\textwidth]{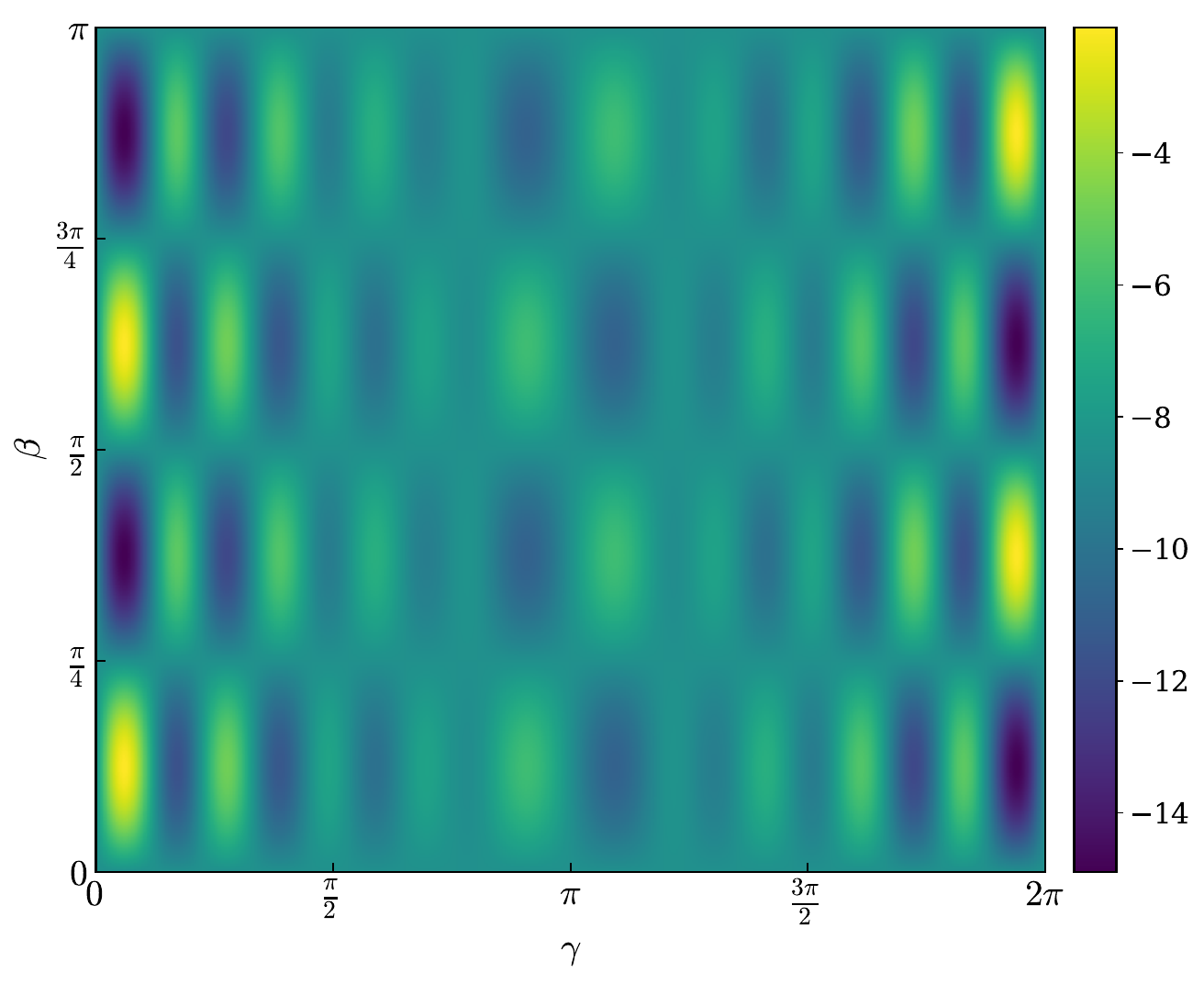}
         \caption{The energy landscape for a $5 \times 5$ QUBO matrix.}
         \label{fig:landscape_q5}
     \end{subfigure}
     \hfill
    \caption{Examples of energy landscapes}
    \label{fig:landscape}
\end{figure}

As a demonstration example, graphs of the energy landscape of a single-layer QAOA were plotted for matrices of sizes $3, 4, 5$. These graphs are presented in Fig. \ref{fig:landscape}.

\subsection{Grover-QAOA}

Grover-QAOA is a modification of the standard QAOA, in which the $X$-mixer is replaced by a Grover mixer (\ref{formula:grover_mixer}). The results of Theorem \ref{theorem:1:general-qaoa} is used for Grover-QAOA. By substituting the Grover mixer into the expansion (\ref{formula:th1}) and expanding the landscape into a Fourier series in $\beta$, one can prove the following theorem.

\begin{theorem}
    Let $\mathcal{I} = (\mathbf{S}, \mathbf{R}, \mathbf{q}, \mathbf{b}, \mathbf{b}')$ be a summation tuple; $\mathbf{S} = (\mathbf{s}_1, \dots, \mathbf{s}_p)$, $\mathbf{s}_j \in \{0, 1\}^{2^n}$; the matrix $\mathbf{R}$ is defined in a similar way; $\mathbf{q} \in \{0, 1\}^{2^n}$; $\mathbf{b}, \mathbf{b'} \in \{0, 1\}^p$. The explicit formula for the energy landscape of the multilayer Grover-QAOA is as follows.
    \begin{align*}
        \begin{split}
            \sum_{\mathcal{I}}  \exp\left(i\sum_{j = 1}^p((E_{\mathbf{s}_j} - E_{\mathbf{r}_j})\gamma_j + (b_j - b_j')\beta_j)\right)c_{\mathcal{I}},
        \end{split}
    \end{align*}
    where 
    \begin{align*}
        \begin{split}
            c_{\mathcal{I}} = \frac{E_{\mathbf{q}}}{2^{pn}}\prod_{j = 1}^p A_{\mathbf{s}_j}^{\mathbf{s}_{j + 1}}(b_j)A_{\mathbf{r}_j}^{\mathbf{r}_{j + 1}}(b_j'),
        \end{split}
    \end{align*}
    \begin{equation*}
        A_{\mathbf{s}_j}^{\mathbf{s}_{j + 1}}(b_j) = (1 - b_j)\delta_{\mathbf{s}_j}^{\mathbf{s}_{j + 1}} + \frac{(-1)^{1 - b_j}}{2^n}.
    \end{equation*}
\end{theorem}
\begin{proof}
    The detailed proof can be found in Appendix \ref{appendix:E:grover}.
\end{proof}

Based on the constructed series, it became clear that the maximum frequency of the landscape along $\beta$ is limited to only three frequencies. This means that a constant number of points will be sufficient to reconstruct the exact form of the landscape in this direction, regardless of the dimensionality of the problem $n$.

\section{Quantum Classical Grid}

\subsection{Search for the global minimum of the first layer}

Based on the structure of the energy landscape, it became clear that as the problem dimension $n$, the number of iterative layers of the QAOA algorithm, and the scale of the QUBO matrix increase, the number of local minima grows extremely rapidly. This indicates that standard algorithms, both gradient and gradient-free, are not capable of guaranteeing the discovery of the global minimum. That is, the probability of falling into a local minimum is extremely high. In this paper, we propose an algorithm for searching for a global minimum that combines point sampling, landscape reconstruction, and gradient descent techniques.

Fix a certain value of the parameter $\beta^*$. Let us look for the global minimum of the one‑dimensional function $E(\beta^*, \gamma)$. Based on the reasoning in Section 3, we know that (1) the function is guaranteed to have a period of $2\pi$; (2) the function has a bounded Fourier spectrum. This means that we can take a certain sample of points and unambiguously reconstruct the form of the function $E(\beta^*, \gamma)$. This can be achieved using the Shannon–Kotelnikov theorem \cite{shannon1949communication}. Let $\nu_{\max}$ be the maximum frequency of such a function. Then the periodicity of the sampling points will satisfy the inequality.
\begin{equation}
    T_s \leqslant \frac{1}{2\nu_{\max} + 1}.
\end{equation}
In the work \cite{vijendran2026near}, the authors have already used this idea and obtained the following relationship:
\begin{equation}\label{eq:kotelnikov}
    \Delta_\gamma \leqslant \frac{2\pi}{2\nu_{\max}(E(\beta^*, \gamma)) + 1}.
\end{equation}
Thus, knowing $\nu_{\max}$, we can uniquely reconstruct the function, and therefore we can accurately find the global minimum. The problem is that initially we do not know the value of $\nu_{\max}$. Thus, the first step of the algorithm is to estimate the maximum frequency.
\newline 

\textbf{Step 1. Rough upper bound estimate of the maximum frequency.}.

According to formula (\ref{nu_max}), the maximum frequency is bounded from above by the difference between the maximum and minimum energies. In the case of the weighted Max-Cut problem, the minimum energy $E_{\min}$ is trivially equal to zero. Indeed, if all vertices are assigned to one set and the second set is left empty, there will be no edges in the cut. This means that the energy will be equal to zero. It is important to note that this only works for graphs without negative weights. If there are negative weights, it is possible to obtain non-zero negative energy even with a non-trivial cut.

Thus, the problem boils down to estimating $E_{\max}$. The simplest estimate is the sum of the absolute values of the elements of the QUBO matrix:
\begin{equation*}
    \mathbf{x}^TQ\mathbf{x} \leqslant \sum_{j, k = 1}^n |Q_{jk}|
\end{equation*}
This estimate may lead to a significant overestimation.

Another upper bound can be obtained from the Rayleigh–Ritz theorem. Consider the spectrum of the QUBO matrix. Let $\lambda_{\min}$ be the minimum eigenvalue, and $\lambda_{\max}$ be the maximum eigenvalue. Then
\begin{equation*}
    \lambda_{\min} \leqslant \frac{\mathbf{x}^TQ\mathbf{x}}{\mathbf{x}^T\mathbf{x}} \leqslant \lambda_{\max}.
\end{equation*}
From the given inequality, obtain the following estimate.
\begin{equation}\label{formula:eigen}
    \mathbf{x}^TQ\mathbf{x} \leqslant \lambda_{\max}\cdot n.
\end{equation}

From formula (\ref{nu_max}), we have that $\nu_{\max}^{\gamma} \leqslant E_{\max} - E_{\min}$. Given that for the weighted Max-Cut problem $E_{\min} = 0$, and using inequality (\ref{formula:eigen}), we obtain
\begin{equation*}
    \nu_{\max}^{\gamma} \leqslant \lambda_{\max} \cdot n.
\end{equation*}

According to formula (\ref{eq:kotelnikov}) and one of the obtained estimates, which denoted as $\nu_{\text{upper}}$, it is not difficult to derive an estimate for the grid step.
\begin{equation*}
    \Delta_\gamma \leqslant \frac{2\pi}{2 \nu_{\text{upper}}(E(\beta^*, \gamma)) + 1}.
\end{equation*}

\textbf{Step 2. Obtaining an estimate of the maximum frequency.} 

Let $\Delta_\gamma$ be the interval estimate obtained at the first step. This estimate is quite rough. However, it has an important property: the interval $[\gamma, \gamma + \Delta_\gamma]$ will contain no more than one oscillation. By having a significantly overestimated upper bound, it is possible to obtain a more accurate estimate of the maximum frequency.

Based on this fact, an algorithm for refining the estimate of the maximum frequency was developed. Let us consider the function \verb|frequency_estimation()|. Let us introduce the necessary notation: $\Delta^{\text{upper}}_\gamma$ — an interval containing no more than one oscillation in $\gamma$; $\varepsilon$ — the step size; $E(\beta^*, \gamma)$ — a $2\pi$-periodic function with a bounded Fourier spectrum, for some fixed $\beta^* \in [0, \pi]$, $h$ — the step increase factor.

The idea behind the algorithm is as follows. First, we determine the interval in which there will be no more than one oscillation. The initial step $\varepsilon$ is determined from the relationship $\varepsilon = \Delta^{\text{upper}}_\gamma / d$, $d > 0$. After that, we start stepping in the direction of increasing the value of the function $f$ until we reach the first point where the sign of the monotonicity of this function changes. The first interval in which the sign changes will be the desired interval estimate. It is important to note that the step will increase exponentially by a factor of $h > 1$.

\begin{algorithm}[H]
\caption{frequency-estimation()}
\label{alg:exact_freq}
\begin{algorithmic}[1]
    \Require The upper limit of the maximum frequency $\nu_{\text{upper}}$
    \Ensure Estimation of the maximum frequency $\nu_{\text{est}}$, $h$ — step increase factor, $d$ — compression factor of the first step, $\beta^*$ — value of the parameter $\beta$ along which the frequency will be estimated.
    \State $\gamma_0 = \text{random}(0, 2\pi)$
    \State $\Delta^{\text{upper}}_\gamma = 2\pi / \nu_{\text{upper}}$
    \State $\varepsilon = \Delta^{\text{upper}}_\gamma / d$
    \State $\gamma = \gamma_0 + \varepsilon$
    \State $f_{\gamma} = E(\beta^*, \gamma),\ f_{\gamma_0} = E(\beta^*, \gamma_0)$
    \State $s = \text{sign}(f_\gamma - f_{\gamma_0})$
    \While{$(s = 1 \leftrightarrow f_\gamma > f_{\gamma_0}) \wedge \gamma \in [0, 2\pi]$}
        \State $\gamma_0 = \gamma$
        \State $\varepsilon = \varepsilon \cdot h$
        \State $\gamma = \gamma + \varepsilon \cdot s$
        \State $f_{\gamma} = E(\beta^*, \gamma)$
    \EndWhile
    \State $\Delta^{\text{est}}_{\gamma} = |\gamma - \gamma_0|$
    \State \Return $\nu_{\text{est}} = 2\pi / \Delta_{\gamma}^{\text{est}}$
\end{algorithmic}
\end{algorithm}

\textbf{Step 3. Quantum grid}

The idea behind the third step is as follows: to select a sufficient number of landscape points so that, using Kotelnikov’s theorem, it becomes possible to fully reconstruct the landscape.

As mentioned earlier, it will be sufficient to take $\gamma$.
\begin{equation*}
    N_{\gamma} = 2 \cdot \nu_{\text{est}} + 1.
\end{equation*}
There is a similar estimate for the parameter $\beta$.
\begin{equation*}
    N_{\beta}^{\text{Standart}} = 4n + 1,
\end{equation*}
where $n$ is the dimension of the problem.

In the previous section, it was revealed that for the Grover ansatz, the frequency with respect to $\beta$ has only three components: $\{-1, 0, 1\}$. This means that for this ansatz, there is a constant estimate of the minimum number of points required for interpolation.
\begin{equation*}
    N_{\beta}^{\text{Grover}} = 2 \cdot 3 + 1 = 7.
\end{equation*}
Based on these estimates, a grid of size $N_\beta \times N_\gamma$ is constructed, and $E(\beta, \gamma)$ is calculated at each point of the grid.
\newline 

\textbf{Step 4. Trigonometric interpolation.}. 

In the fourth step, we construct a two‑dimensional trigonometric interpolant $f(\beta, \gamma)$ using the fast Fourier transform.
\newline 

\textbf{Step 5. Search for the global minimum.} 

The final step involves finding the global minimum of the function $f(\beta, \gamma)$ using a denser grid. As a result, we find the global minimum of the landscape $E(\beta, \gamma)$ when $p = 1$, since the function $f$ will coincide with the function $E$, except that the function $f$ will not require calling a quantum computer.

\begin{figure}
    \centering
    \includegraphics[width=1\linewidth]{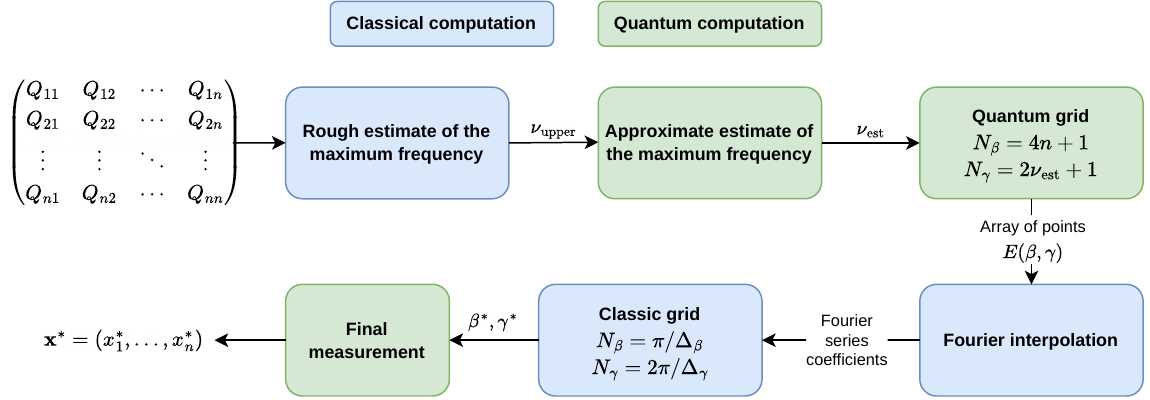}
    \caption{\fontsize{8}{10}\selectfont The algorithm for finding the global minimum of a single-layer QAOA. Blue blocks represent the operation of a classical computer. Green blocks correspond to the operation of a quantum computer.}
    \label{fig:algorithm}
\end{figure}

The algorithm’s operation scheme can be found in Fig. \ref{fig:algorithm}. It is also worth noting that the developed algorithm is a variation of the method proposed in the work \cite{lai2026interpolation}. The distinctive feature of our approach lies in applying the interpolation approach directly to the QAOA algorithm, as well as in the algorithm for estimating the maximum frequency of the energy landscape.

\subsection{Finding the optimal solution in the case of more than one layer.}

\begin{figure}[!h]
    \centering
    \includegraphics[width=0.9\linewidth]{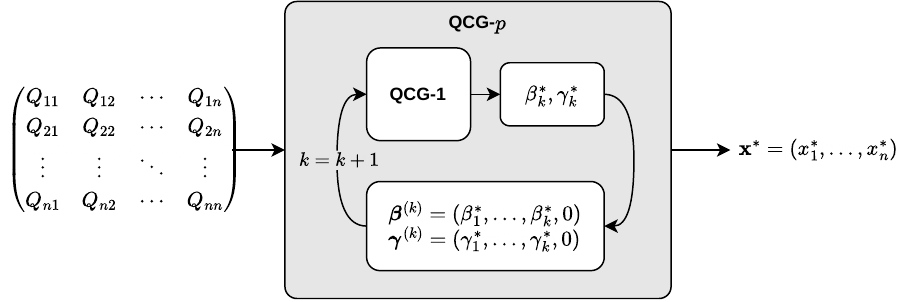}
    \caption{\fontsize{8}{10}\selectfont The algorithm for finding the optimal values of the variational parameters of the multilayer QAOA. QCG stands for Quantum Classical Grid.}
    \label{fig:qcg}
\end{figure}

The algorithm described in the previous section allows us to find the global minimum of a single-layer QAOA. In practice, a single layer will not be sufficient. We proposed the following variant of a multi-layer algorithm. First, we find the global minimum for $p = 1$. We fix certain values of $\beta^*_1, \gamma^*_1$. After that, we repeat our algorithm with the fixed values of the variational parameters for $p = 1$. After that the functional $E_2(\beta_1^*, \beta, \gamma_1^*, \gamma)$ is optimized. The result is the optimal values $\beta_2^*, \gamma_2^*$. This procedure is repeated as many times as needed until we reach the fixed level $p$. The algorithm’s operation scheme can be found in Fig. \ref{fig:qcg}.

\subsection{Asymptotic analysis of the algorithm}

Obtaining an asymptotic estimate of the algorithm’s running time consists of two parts: classical and quantum. Let’s start with the quantum part. The quantum part of the algorithm consists of two parts: obtaining an estimate $\nu_{\text{est}}$ and searching the lattice. We obtain the frequency estimate for a fixed $\beta$ by exponentially increasing the step by a factor of $h > 1$.

The runtime estimation for our algorithm is presented in Appendix \ref{app:our_alg}. The number of quantum computer runs is $\BigO(\log(nC))$.

The number of points in the lattice is $N_{\gamma} \times N_{\beta}$, which corresponds to the asymptotic behavior $\BigO(n \cdot \nu_{\text{est}}) \sim \BigO(n \cdot \nu_{\max})$. The frequency $\nu_{\max}$ is estimated. The maximum frequency is bounded from above by the maximum energy of the QUBO matrix with zero minimum energy. Let $\exists C > 0\ \forall i, j \in {1, \dots, n}$ $|Q_{ij}| \leqslant C$. Then
\begin{equation*}
    \nu_{\max} \leqslant E_{\max} \leqslant \sum_{i, j = 1}^n |Q_{ij}| \leqslant Cn^2.
\end{equation*}
Therefore, the asymptotic behavior of the maximum frequency is $\BigO(Cn^2)$.

As a result, the following asymptotic estimate of the quantum computer’s runs is obtained.
\begin{equation*}
    \BigO(\log(nC) +n^3\cdot C),
\end{equation*}
which is equivalent to $\BigO(n^3\cdot C)$. That is, our estimation algorithm requires a negligibly small number of calls to the quantum computer. For the Grover ansatz, the estimate will be somewhat different. The required number of points along $\beta$ is constant. This means the asymptotic behavior of the quantum lattice will take the form $\BigO (n^2 \cdot C)$.

Classical processing also consists of several parts. The first part is a rough estimate of the maximum frequency. Depending on the chosen method, the asymptotics will be different. But in any case, it will be polynomial, i.e., $\BigO(\text{poly}(n))$. The asymptotics for computing the function $E(\beta, \gamma)$ at a single point is $\BigO(n^2)$, since to form a quantum circuit we need to iterate through all elements of the QUBO matrix. There are $\BigO(n^3 \cdot C)$ such points, which means that in total, for a classical computer, we get $\BigO(n^4\cdot C)$. Next, the fast Fourier transform is $\BigO(n^3\log n)$. And finally, the search for the global minimum using a classical lattice. This is the longest stage. After the Fourier transform, there will be no more than $\BigO(n^2 \cdot C)$ terms in the Fourier series expansion. In total, there will be $N_\gamma^{c} \times N_\beta^c$ such points. Then the final asymptotics will take the form
\begin{equation*}
    \BigO\left(\text{poly}(n) + n^4\cdot C + n^3
    \log n + n^2 \cdot C\cdot N_\gamma^{c} \cdot N_\beta^c \right).
\end{equation*}
Let $\delta$ be the lattice spacing. Then $N_\gamma^{c} \cdot N_\beta^c = 2\pi^2 / \delta^2$. The degree of the polynomial in the first term is no greater than 4. Then the estimate can be simplified to
\begin{equation*}
    \BigO(n^4 \cdot C + n^2 \cdot C / \delta^2).
\end{equation*}

It is worth noting that the obtained estimate is valid for searching for the global minimum on a single layer. For an arbitrary $p$, the number of energy landscape calculations on a quantum computer will be directly proportional to $p$. In the classical case, the time required to construct the quantum circuit will increase, also in direct proportion to $p$.

\section{Experiments}\label{discussion}

To demonstrate the functionality of the proposed algorithm, two experiments were conducted: a baseline with a known value of $\nu_{\max}$ and a test of our algorithm.

A dataset of QUBO matrices was generated for the weighted Max-Cut problem with dimensions ranging from 5 to 10; the graphs are sparse, with integer weights. For each graph $G$, a metric was calculated.
\begin{equation*}
    r(G) = \frac{\text{Alg-Cut}(G)}{\text{Max-Cut}(G)},
\end{equation*}
where $\text{Alg-Cut}(G)$ is the total weight of the edges in the obtained cut, and $\text{Max-Cut}(G)$ is the total weight of the edges in the optimal cut. The value of $\text{Max-Cut}(G)$ was calculated for each graph by exhaustive search. For each dimension $n$, a sample $\mathcal{G}_n$ of 10 random graphs was formed. And for each such sample, the arithmetic mean quality was calculated.
\begin{equation*}
    \langle r\rangle_n \equiv \frac{1}{|\mathcal{G}_n|}\sum_{G \in \mathcal{G}_n} r(G).
\end{equation*}

\begin{figure}[H]
    \centering
    \includegraphics[width=1\linewidth]{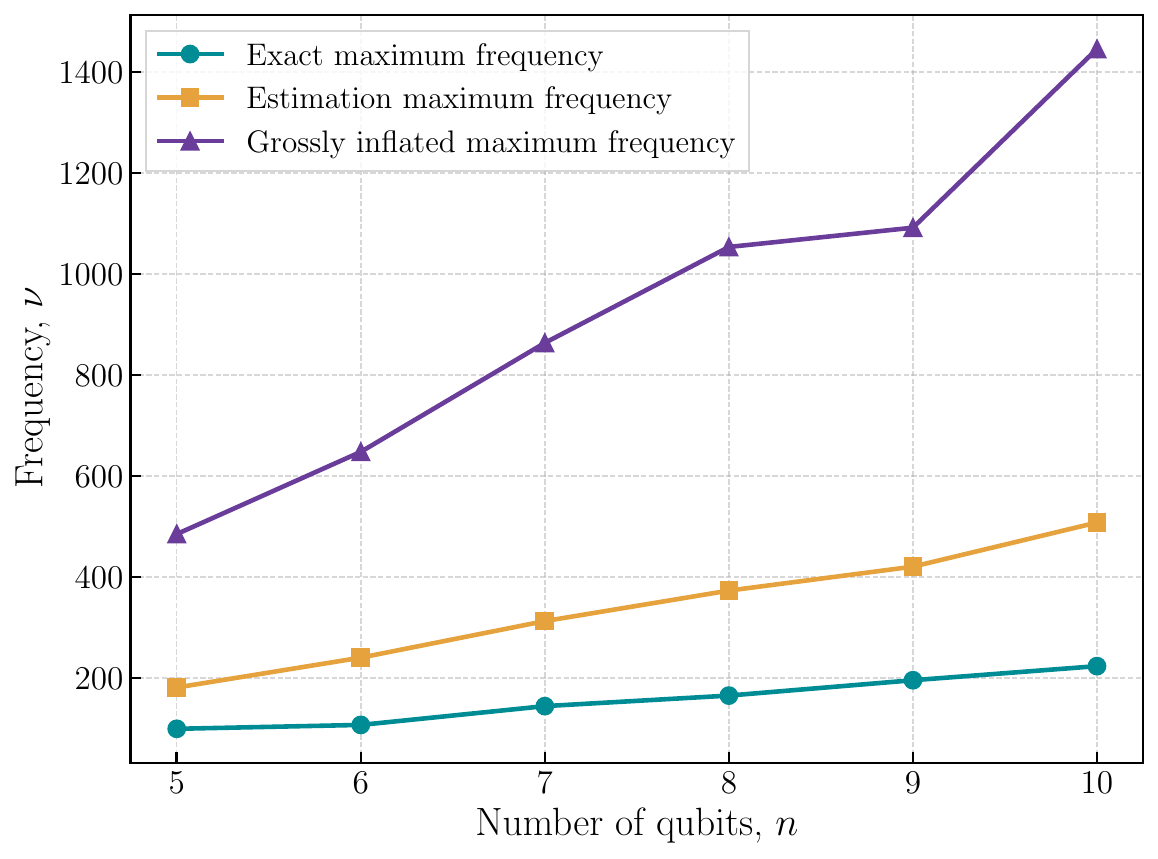}
    \caption{\fontsize{8}{10}\selectfont Graphs showing the dependence of the maximum energy landscape frequency of a single-layer QAOA at a fixed $\beta$. The green line represents the average true maximum cut of the weighted graph. The purple line represents a rough estimate of the frequency. The gold line corresponds to our algorithm for estimating the maximum frequency.}
    \label{fig:frequency_comparison}
\end{figure}

The QUBO matrices were selected in such a way that as the dimensionality $n$ increased, the value limiting the total weight also increased. This was done deliberately, since such a trend will be observed in real‑world problems. Figure \ref{fig:frequency_comparison} shows a comparison of the maximum frequency obtained using various algorithms, depending on the dimensionality $n$.

\subsection{Standart QAOA}

\begin{figure}[!h]
    \centering
    \includegraphics[width=1\linewidth]{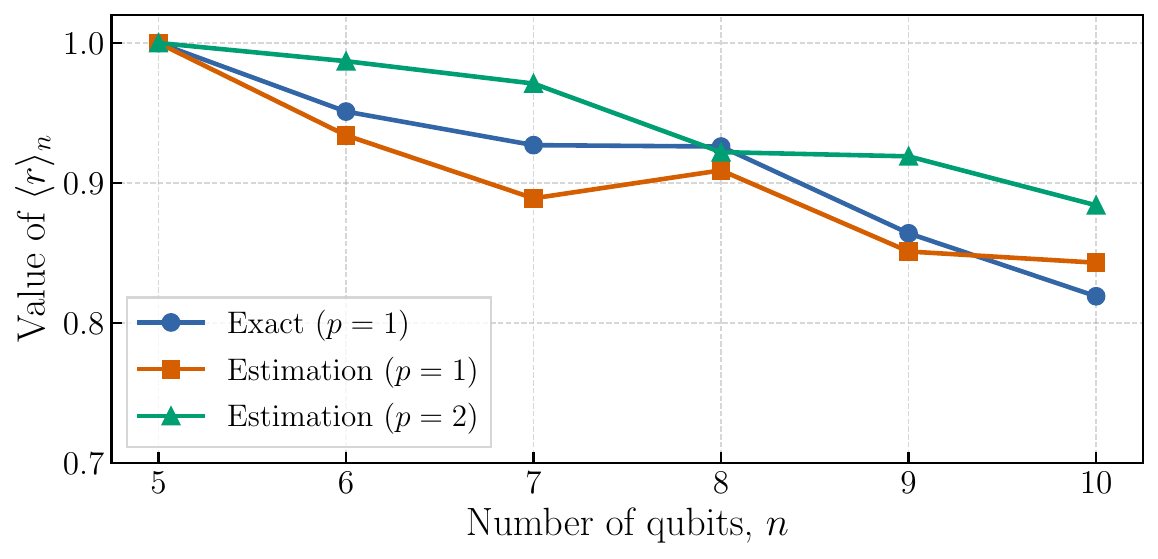}
    \caption{\fontsize{8}{10}\selectfont The graph shows the dependence of the average quality $\langle r\rangle_n$ on the dimension $n$. The horizontal axis indicates the number of qubits, and the vertical axis shows the value of the metric $\langle r\rangle_n$. The blue graph corresponds to the algorithm with a pre‑known maximum frequency, the orange graph corresponds to our algorithm with $p = 1$, and the green graph corresponds to the proposed algorithm with $p = 2$.}
    \label{fig:quality_comparison}
\end{figure}

The first algorithm assumes knowledge of the true maximum frequency, while the second algorithm provides an approximate estimate. An algorithm for $p = 2$ was also developed. The idea is as follows: first, for $p = 1$, we find the optimal values of the variation parameters, fix them, and then repeat the procedure for determining the optimal variation parameters, but this time for the second layer. The results of this experiment are presented in Fig. \ref{fig:quality_comparison}.

Based on the experimental results, two conclusions can be drawn: (1) the proposed algorithm for estimating the maximum frequency allows finding a frequency close to the original one; (2) the quality of the algorithm’s performance with the maximum frequency estimation and the quality of the algorithm’s performance with a pre‑found solution are comparable. The proposed algorithm does work, but it runs up against the fundamental limitation of the single‑layer QAOA algorithm.

\begin{figure}[!h]
    \centering
    \includegraphics[width=1\linewidth]{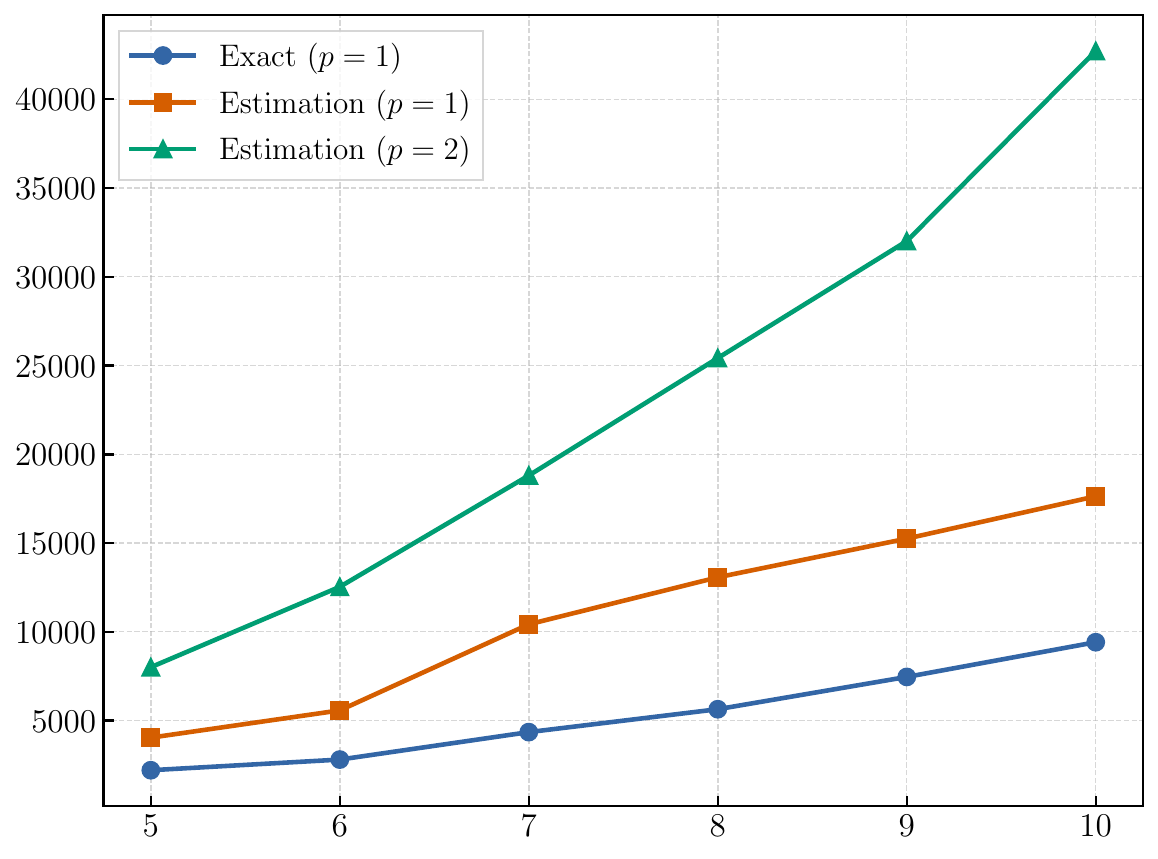}
    \caption{\fontsize{8}{10}\selectfont The graph shows the dependence of the average number of runs of a quantum computer on the dimension $n$. The horizontal axis indicates the number of qubits, and the vertical axis shows the average number of runs of the quantum computer. The blue graph corresponds to the algorithm with a pre‑known maximum frequency; the orange graph corresponds to our algorithm with $p = 1$; the green graph corresponds to the proposed algorithm with $p = 2$.}
    \label{fig:evaluations_comparison}
\end{figure}

In addition to the quality metric, the most important indicator is the required number of quantum computer runs. Measurements of this value were taken as part of the experiment. The results are presented in Fig. \ref{fig:evaluations_comparison}.

The graphs show that the growth in the average number of runs when using the algorithm to estimate the maximum frequency is approximately doubled compared to the basic version of the algorithm with a known maximum frequency.

\subsection{Grover-QAOA}

\begin{figure}[!h]
    \centering
    \includegraphics[width=1\linewidth]{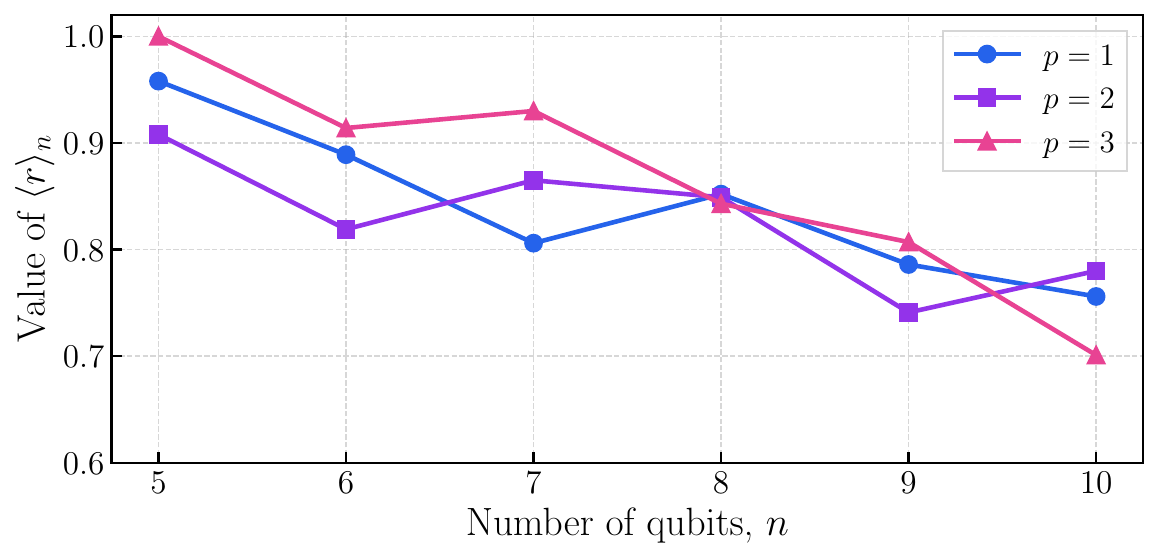}
    \caption{\fontsize{8}{10}\selectfont The graphs show the dependence of the average quality $\langle r \rangle_n$ on the dimension $n$ for the Grover ansatz. The horizontal axis indicates the number of qubits, and the vertical axis shows the value of the metric $\langle r \rangle_n$. The blue line corresponds to one layer, the purple line to two layers, and the pink line to three layers.}
    \label{fig:grover_quality}
\end{figure}

\begin{figure}[!h]
    \centering
    \includegraphics[width=1\linewidth]{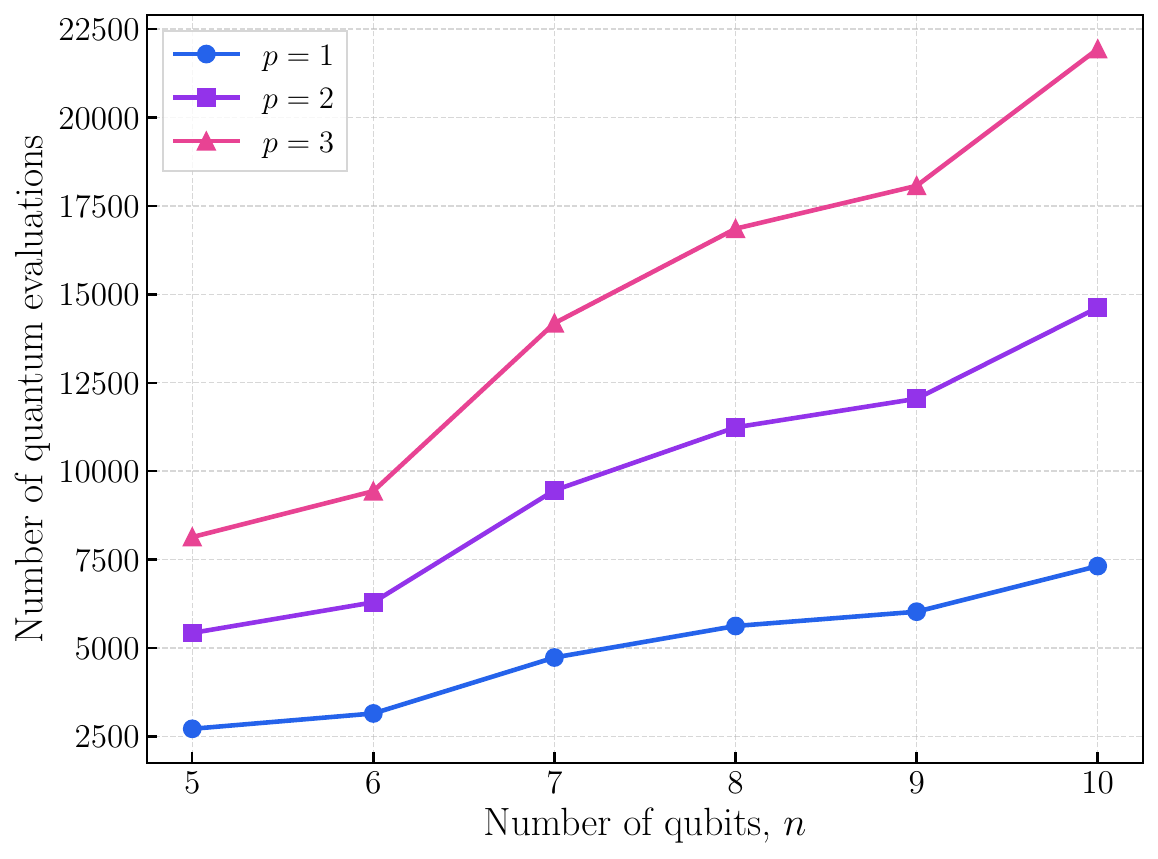}
    \caption{\fontsize{8}{10}\selectfont The graph shows the dependence of the average number of quantum computer runs on the dimension $n$. The horizontal axis indicates the number of qubits, and the vertical axis shows the average number of quantum computer runs. The blue line corresponds to one layer, the purple line to two layers, and the pink line to three layers.}
    \label{fig:grover_count}
\end{figure}

Experiments were also conducted with a Grover mixer. The main feature of the Grover ansatz is the small number of energy landscape points that need to be computed using a quantum computer, compared to the standard ansatz. Ten QUBO matrices were generated for the weighted Max-Cut problem for given dimensions $n \in \{5, \dots, 10\}$. For each matrix, runs were carried out for one, two, and three layers. In Fig. \ref{fig:grover_quality} the experiment results are displayed.
From the graph, it is clear that the Grover ansatz is no longer as stable as the standard QAOA. From Fig. \ref{fig:grover_quality}, it is evident that in some cases, increasing the number of layers yields a more optimal result. However, on average, the performance of the Grover ansatz is worse than that of the standard QAOA. Additionally, an assessment was made of the required number of calculations of energy landscape points. In Fig. \ref{fig:grover_count} dependency is presented.
From the graph, it can be observed that the number of energy landscape point calculations is significantly lower than for the standard QAOA. Thus, the standard QAOA produces a more accurate and stable result, but it requires more energy landscape point calculations. The Grover ansatz yields a less accurate result but requires a significantly smaller number of calculations. Therefore, it is impossible to definitively state that one method is superior to the other. In various scenarios, both the standard QAOA and the Grover ansatz may be applicable.

\section{Discussion}\label{discussion}

The obtained results can be divided into two groups: theoretical and experimental. Within the framework of the theoretical study, explicit analytical expressions were derived for multilayer QAOA for the standard and Grover ansatzes. The derived analytical expressions may be useful for studying certain classes of problems. In the experimental part, algorithms for searching for optimal values of variational parameters were implemented. The main advantage of the algorithm is that it achieves a global minimum on a single layer. To achieve the minimum, a dense quantum lattice is not required; only a certain predetermined number of energy landscape calculations is sufficient. Of course, at the current moment, this number is still high for modern quantum computers. It has been shown that the Grover ansatz is significantly superior to the standard ansatz in this respect. Essentially, the lattice dimension for the Grover ansatz depends on the problem dimension $n$ only indirectly, since it depends only on the upper bound of the maximum weight. As an example of suitable problems, we can consider the unweighted Max-Cut problem.

The concept of reapplying our algorithm to subsequent layers deserves special attention. The algorithm is capable of finding the global minimum for the first layer. However, searching for the global minimum on the second layer is complicated by the fact that the optimal parameters found on the first layer will not necessarily be optimal on the second layer. We have shown that the algorithm yields small improvements, but without any analytical guarantee. Thus, a promising direction for research is to generalize it to many layers. It may be worth taking various symmetries into account and conducting the search within a certain limited region. Searching using a lattice in a $2p$-dimensional space does not seem reasonable, since the number of points will grow exponentially with $p$. It is also possible to use the method of variable directions.

\section{Conclusion}\label{conclusion}

As part of the study, work was carried out on an analytical investigation of the landscape. Explicit formulas were obtained for the standard QAOA and the Grover ansatz. It was observed that the maximum landscape frequency with respect to $\gamma$ is bounded from above by the value $E_{\max} - E_{\min}$, and the maximum landscape frequency with respect to $\beta$ is bounded by twice the dimension of the problem in the case of the standard QAOA and by a constant in the case of Grover. A quantum algorithm for approximate estimation of the maximum frequency was developed, operating in $\BigO(\log(nC))$ evaluations of the energy landscape value. A hybrid quantum-classical algorithm for global minimum search on a single layer was developed, requiring a polynomial number of energy landscape evaluations. The idea of sequentially searching for the minimum on larger layers with a fixed optimum of the previous layer was proposed. All proposed algorithms were tested, and their functionality was demonstrated. It has been empirically shown that the maximum frequency estimation algorithm consistently produces a slightly overestimated value, but significantly less than the rough estimate. It has been demonstrated that the approach of sequentially searching for optimal values yields a more optimal result. The Grover ansatz turned out to be worse than the standard QAOA in terms of solution quality, but significantly more efficient in terms of the number of quantum computer calls. Thus, the developed methods can be used to solve optimization problems of small dimensions right now.

\section{Supplementary materials}\label{addition}

All experiments were conducted using a problem‑solving framework in the form of QUBO on a gate architecture.
The source code can be found in the GitHub repository at the link \cite{github}.

\bibliography{bib/bibliography}

\appendix

\onecolumngrid

\section{Fourier transform of a generalized parametrized quantum circuit}\label{appendix:A:general_fourier}

Let us consider a parametrized quantum circuit
\begin{equation}
    U(\boldsymbol{\beta}, \boldsymbol{\gamma}) = \prod_{j = 1}^p W_j(\beta_j)e^{-i\gamma_j\hat{H}_{C, j}},
\end{equation}
where $W_j(\beta)$ is a parametrized unitary operator, and $\hat{H}_{C,j}$ is the $j$-th cost Hamiltonian.
In the general case, it is assumed that the Hamiltonian is not diagonal. First, we diagonalize all the cost Hamiltonians $\hat{H}_{C,j} = V_j^{\dagger}\Sigma_jV_j$, where $V_j$ is a unitary operator, and $\Sigma_j$ is a diagonal matrix. Substituting the constructed expansions into the original operator, we obtain
\begin{equation}
    U(\boldsymbol{\beta}, \boldsymbol{\gamma}) = \prod_{j = 1}^p W_j(\beta_j) V_j^\dagger e^{-i\gamma_j \Sigma_j}V_j.
\end{equation}
Let us introduce an additional notation: $T_j(\beta) \equiv W_j(\beta) V_j^{\dagger}$. The introduced operator will also be unitary. Then
\begin{equation}
    U(\boldsymbol{\beta}, \boldsymbol{\gamma}) = \prod_{j = 1}^p T_j(\beta_j) e^{-i\gamma_j \Sigma_j}V_j.
\end{equation}

Let $E^j_{\mathbf{s}}$ be the eigenvalue of the matrix $\hat{H}_{C,j}$ corresponding to the vector $\mathbf{s}$. Then, by explicitly multiplying the matrices, we obtain the following expansion for the element of the $\mathbf{u}$‑th row and $\mathbf{v}$‑th column.
\begin{equation}
    U(\boldsymbol{\beta}, \boldsymbol{\gamma})^{\mathbf{u}}_{\mathbf{v}} = \sum_{\mathbf{S}, \mathbf{R}}\exp\left(-i\sum_{j = 1}^p E^j_{\mathbf{s}_j} \gamma_j\right) (T^p(\beta_p))^{\mathbf{u}}_{\mathbf{s}_p} (V^p)^{\mathbf{s}_p}_{\mathbf{r}_{p-1}} (T^{p-1}(\beta_{p-1}))^{\mathbf{r}_{p - 1}}_{\mathbf{s}_{p-1}} (V^{p-1})^{\mathbf{s}_{p-1}}_{\mathbf{r}_{p-2}} \dots (T^1(\beta_1))^{r_1}_{\mathbf{s}_1} (V^1)^{\mathbf{s}_1}_{\mathbf{v}},
\end{equation}
where $\mathbf{u}, \mathbf{v}, \mathbf{s}_j, \mathbf{r}_k \in \{0, 1\}^n$, $j \in \{1, \dots, p\}$, $k \in \{1, \dots, p -1\}$, $\mathbf{S} = (\mathbf{s}_1, \dots, \mathbf{s}_p)$, $\mathbf{R} = (\mathbf{r}_1, \dots, \mathbf{r}_{p - 1})$. Or in a more compact form
\begin{equation}
    U(\boldsymbol{\beta}, \boldsymbol{\gamma})^{\mathbf{u}}_{\mathbf{v}} = \sum_{\mathbf{S}} \exp\left(-i\sum_{j = 1}^p E^j_{\mathbf{s}_j} \gamma_j\right) c_{\mathbf{S}}(\boldsymbol{\beta})^{\mathbf{u}}_{\mathbf{v}},
\end{equation}
where
\begin{equation}
    c_{\mathbf{S}}(\boldsymbol{\beta})^{\mathbf{u}}_{\mathbf{v}} = \sum_{\mathbf{R}}(T^p(\beta_p))^{\mathbf{u}}_{\mathbf{s}_p} (V^p)^{\mathbf{s}_p}_{\mathbf{r}_{p - 1}} (T^{p-1}(\beta_{p-1}))^{\mathbf{r}_{p - 1}}_{\mathbf{s}_{p-1}} (V^{p-2})^{\mathbf{s}_{p-1}}_{\mathbf{r}_{p-2}} \dots (T^1(\beta_1))^{\mathbf{r}_1}_{\mathbf{s}_1} (V^1)^{\mathbf{s}_1}_{\mathbf{v}}.
\end{equation}
\qed

\section{Fourier transform of the energy landscape of QAOA with an arbitrary mixer}\label{appendix:B:generalQAOA}

Let’s make a few simplifications for the generalized model. Assume that the Hamiltonians on different layers will be the same. Second, the Hamiltonian is diagonal. That is, $\hat{H}_{C,j} = \hat{H}_C$. In this case, $V_j = V_j^{\dagger} = I$ and $T_j(\beta_j) = W_j(\beta_j)$. Then the Fourier expansion coefficients will take the form
\begin{equation}
    c_{\mathbf{S}}(\boldsymbol{\beta})^{\mathbf{u}}_{\mathbf{v}} = (W^p(\beta_p))^{\mathbf{u}}_{\mathbf{s}_p} (W^{p-1}(\beta_{p-1}))^{\mathbf{s}_p}_{\mathbf{s}_{p-1}} \dots (W^1(\beta_1))^{\mathbf{s}_2}_{\mathbf{s}_1}\delta^{\mathbf{s}_1}_{\mathbf{v}}.
\end{equation}
The Fourier spectrum of the energy landscape is given by:
\begin{equation}
    \Omega = \{E_{\mathbf{s}},\  \mathbf{s} \in \{0, 1\}^n\}.
\end{equation}
Let’s determine the state
\begin{equation}
    \ket{\boldsymbol{\beta}, \boldsymbol{\gamma}} = U(\boldsymbol{\beta}, \boldsymbol{\gamma})\ket{+}.
\end{equation}

Let’s find the $\mathbf{u}$‑th element of the vector $\ket{\boldsymbol{\beta}, \boldsymbol{\gamma}}$
\begin{equation}
    \ket{\boldsymbol{\beta}, \boldsymbol{\gamma}}^{\mathbf{u}} = \sum_{\mathbf{q}} U(\boldsymbol{\beta}, \boldsymbol{\gamma})^{\mathbf{u}}_{\mathbf{q}} \ket{+}^{\mathbf{q}} = \frac{1}{\sqrt{2^n}}\sum_\mathbf{q} \left( \sum_{\mathbf{S}} \exp\left(-i\sum_{j = 1}^p E_{\mathbf{s}_j} \gamma_j\right) c_{\mathbf{S}}(\boldsymbol{\beta})^{\mathbf{u}}_{\mathbf{q}} \right)
\end{equation}
The energy landscape is the mathematical expectation of the quantum observable $\hat{H}_C$ in the state $\ket{\boldsymbol{\beta}, \boldsymbol{\gamma}}$.
\begin{equation}
    \bra{\boldsymbol{\beta}, \boldsymbol{\gamma}}\hat{H}_C\ket{\boldsymbol{\beta}, \boldsymbol{\gamma}} = \frac{1}{2^n}\sum_{\mathbf{S}, \mathbf{R}, \mathbf{q}}E_{\mathbf{q}} \exp \left(i\sum_{j} (E_{\mathbf{s}_j} - E_{\mathbf{r}_j})\gamma_j \right)(c_{\mathbf{S}}(\boldsymbol{\beta})^\mathbf{q})^{*}c_{\mathbf{R}}(\boldsymbol{\beta})^\mathbf{q}.
\end{equation}

\section{Fourier transform of the energy landscape of the standard QAOA}\label{appendix:C:standartQAOA}

Let us consider the standard QAOA, in which an arbitrary mixer is replaced by an $X$-mixer: $\hat{H}_M = \sum_m X_m$. Let us find an expression for the energy landscape in this case. To do this, we diagonalize the mixer using the $n$-qubit Walsh–Hadamard transform $H^{\mathbf{u}}_{\mathbf{v}} = \frac{1}{\sqrt{2^n}}(-1)^{\mathbf{u} \cdot \mathbf{v}}$.
\begin{equation}
    W_j(\beta_j) = \exp\left( -i\beta_j \hat{H}_M \right) = \exp\left(-i\beta_j \sum_{m = 1}^n X_{m}\right) = H^\dagger\exp\left( -i\beta_j \sum_{m = 1}^n Z_m \right)H.
\end{equation}
Let us determine the type of the element in the sum of Pauli $Z$-matrices.
\begin{equation}
    \sum_{m = 1}^n (Z_m)^{\mathbf{u}}_{\mathbf{v}} = \sum_{m = 1}^n (-1)^{v_m}\delta_\mathbf{v}^{\mathbf{u}}.
\end{equation}
It is easy to notice that for any binary vector $\mathbf{x}$, the following relationship holds:
\begin{equation}
    \sum_{i = 1}^N(-1)^{x_i} = n - 2\|\mathbf{x}\|_h,
\end{equation}
where $\|\cdot\|_h$ is the Hamming distance. Then
\begin{equation}
    \sum_{m = 1}^n (Z_m)^{\mathbf{u}}_{\mathbf{v}} = (n - 2\|\mathbf{v}\|_h)\delta^{\mathbf{u}}_{\mathbf{v}} = \lambda_{\mathbf{v}}\delta^{\mathbf{u}}_{\mathbf{v}},
\end{equation}
where the notation $\lambda_{\mathbf{v}} \equiv n - 2\|\mathbf{v}\|_h$ was introduced. From the resulting relationship, the operator $W_j(\beta)$ can be expressed
\begin{equation}
    W_j(\beta_j)^{\mathbf{u}}_{\mathbf{v}} = \frac{1}{2^n} \sum_{\mathbf{s}} (-1)^{(\mathbf{u} \oplus \mathbf{v})\cdot\mathbf{s}}\exp\left(-i\beta_j\lambda_{\mathbf{s}}\right).
\end{equation}
Let’s define the expression $c_{\mathbf{S}}(\boldsymbol{\beta})$
\begin{equation}\label{C7}
    c_{\mathbf{S}}(\boldsymbol{\beta})^{\mathbf{u}} = \frac{1}{2^{np}}\sum_{\mathbf{R}}\exp\left(-i\sum_{j  =1}^p\lambda_{\mathbf{r}_j}\beta_j \right)(-1)^{\mathbf{u}\cdot\mathbf{r}_p \oplus \sum_{j = 2}^p \mathbf{s}_j \cdot (\mathbf{r}_j \oplus \mathbf{r}_{j - 1}) \oplus \mathbf{s}_1 \cdot \mathbf{r}_1}. 
\end{equation}
As a result, the energy landscape will take on a certain form
\begin{align}
    \begin{split}
        E_p(\boldsymbol{\beta}, \boldsymbol{\gamma}) = \frac{1}{2^{(2p + 1)n}}\sum_{\mathbf{S}, \mathbf{R}, \mathbf{q}, \mathbf{U}, \mathbf{V}} E_{\mathbf{q}}&\exp\left( i\sum_{j = 1}^p \left( (E_{\mathbf{s}_j} - E_{\mathbf{r}_j})\gamma_j + (\lambda_{\mathbf{u}_j} - \lambda_{\mathbf{v}_j})\beta_j \right) \right)\\&(-1)^{\mathbf{q}\cdot (\mathbf{u}_p \oplus \mathbf{v}_p) + \sum_{j = 2}^p (\mathbf{s}_j \cdot (\mathbf{u}_j \oplus \mathbf{u}_{j - 1}) \oplus \mathbf{r}_j \cdot (\mathbf{v}_j \oplus \mathbf{v}_{j - 1})) \oplus \mathbf{s}_1 \cdot \mathbf{u}_1 \oplus \mathbf{r}_1 \cdot\mathbf{v}_1 }.
    \end{split}
\end{align}

\section{Sufficient condition for periodicity}\label{appendix:period}

\begin{proof}
    To prove the stated claim, it is sufficient to show that the equality holds true.
    \begin{equation}
        |\beta^*, \gamma + 2\pi k\rangle = |\beta^*, \gamma\rangle.
    \end{equation}
    Let’s write out the left‑hand side of the equation.
    \begin{equation}
        |\beta^*, \gamma + 2\pi k\rangle = e^{-i\beta\hat{H}_0}e^{-i(\gamma + 2\pi k)\hat{H}}|+\rangle = \sum_{\mathbf{x} \in \{0, 1\}^n}e^{-i\beta\hat{H}_0}e^{-i(\gamma + 2\pi k)\hat{H}}|\mathbf{x}\rangle
    \end{equation}
    Furthermore, we note that $\hat{H}|\mathbf{x}\rangle = E_{\mathbf{x}}|\mathbf{x}\rangle$, where $E_{\mathbf{x}} = \mathbf{x}^TQ\mathbf{x}$. Then
    \begin{equation}
        |\beta^*, \gamma + 2\pi k\rangle =  \sum_{\mathbf{x} \in \{0, 1\}^n}e^{-i\beta\hat{H}_0}e^{-i(\gamma + 2\pi k)E_{\mathbf{x}}}|\mathbf{x}\rangle = \sum_{\mathbf{x} \in \{0, 1\}^n}e^{-i\beta\hat{H}_0}e^{-i\gamma E_{\mathbf{x}}}e^{-2\pi ki E_{\mathbf{x}}}|\mathbf{x}\rangle.
    \end{equation}
    If $E_{\mathbf{x}} \in \mathbb{Z}$, then the factor $e^{-2\pi ki E_{\mathbf{x}}} = 1$, which proves the given statement.
\end{proof}

\section{Fourier transform of the Grover-QAOA energy landscape}\label{appendix:E:grover}

Derive an explicit formula for the energy landscape for the Grover mixer. Also diagonalize the mixer.
\begin{equation}
    \hat{H}_M = \ket{+}\bra{+} = H\ket{0}\bra{0}H.
\end{equation}
It is obvious that the eigenvalues of the Grover mixer are $0$ and $1$. This means that the difference between the eigenvalues can take three values: $-1, 0, 1$.

Let’s analyze expression (\ref{C7}), specifically the power at $-1$.
\begin{equation}
    \mathbf{u}\cdot\mathbf{r}_p \oplus \sum_{j = 2}^p \mathbf{s}_j \cdot (\mathbf{r}_j \oplus \mathbf{r}_{j - 1}) \oplus \mathbf{s}_1 \cdot \mathbf{r}_1 \equiv \sum_{j = 1}^{p} (\mathbf{s}_{j + 1} \oplus \mathbf{s}_j)\cdot\mathbf{r}_j,
\end{equation}
if an additional designation is introduced $\mathbf{s}_{p + 1} \equiv \mathbf{u}$. We should also take into account that $\lambda_\mathbf{u} = \delta_{\mathbf{u}, \mathbf{0}}$. Now let’s substitute this back into formula (\ref{C7})
\begin{equation}
    c_{\mathbf{S}}(\boldsymbol{\beta})^{\mathbf{u}} = \prod_{j = 1}^p \left( \frac{1}{2^n} \sum_{\mathbf{R}} e^{-i\delta_{\mathbf{r}_j, \mathbf{0}}\beta_j} (-1)^{(\mathbf{s}_{j + 1} \oplus \mathbf{s}_j)\cdot \mathbf{r}_j} \right)
\end{equation}
Use the relationship
\begin{equation}
    \sum_{\mathbf{y} \neq \mathbf{0}}(-1)^{\mathbf{x}\cdot\mathbf{y}} = 2^n\delta_{\mathbf{x}, \mathbf{0}} - 1
\end{equation}
one gets
\begin{equation}
    c_{\mathbf{S}}(\boldsymbol{\beta})^{\mathbf{u}} = \prod_{j = 1}^p \left( \left( \delta_{\mathbf{s}_j}^{\mathbf{s}_{j_{i + 1}}} - \frac{1}{2^n} \right) + \frac{1}{2^n}e^{-i\beta_j} \right).
\end{equation}
When expanding the product, in each factor we can take either the frequency $b_j = 0$ or $b_j = 1$ with a coefficient
\begin{equation}
    A_{\mathbf{s}_j}^{\mathbf{s}_{j + 1}}(b_j) = (1 - b_j)\delta_{\mathbf{s}_j}^{\mathbf{s}_{j + 1}} + \frac{(-1)^{1 - b_j}}{2^n}.
\end{equation}
As a result, one can get
\begin{equation}
    c_{\mathbf{S}}(\boldsymbol{\beta})^{\mathbf{u}} = \sum_{\mathbf{b} \in \{0, 1\}^p}\exp\left(-i\sum_{j = 1}^p  b_j \beta_j \right)\prod_{j = 1}^p A_{\mathbf{s}_j}^{\mathbf{s}_{j + 1}}(b_j).
\end{equation}
It remains to be determined what significance this has for the energy landscape.
\begin{align}
    \begin{split}
        E_p(\boldsymbol{\beta}, \boldsymbol{\gamma}) = \frac{1}{2^{pn}}\sum_{\mathbf{S}, \mathbf{R}, \mathbf{q}} \sum_{\mathbf{b}, \mathbf{b}' \in \{0, 1\}^p} E_{\mathbf{q}}\exp\left(i\sum_{j = 1}^p((E_{\mathbf{s}_j} - E_{\mathbf{r}_j})\gamma_j + (b_j - b_j')\beta_j)\right)\prod_{j = 1}^p A_{\mathbf{s}_j}^{\mathbf{s}_{j + 1}}(b_j)A_{\mathbf{r}_j}^{\mathbf{r}_{j + 1}}(b_j').
    \end{split}
\end{align}

\section{Asymptotic analysis of the running time of the algorithm for determining the approximate maximum frequency.}\label{app:our_alg}

Let’s make an estimate in the worst‑case scenario. Let’s fix some $\beta^* \in [0, \pi]$. We’ll set the initial value of $\gamma$ to zero. Let $d$ be the compression factor of the first step, and $h$ be the step increase factor. According to the algorithm description, the step $\varepsilon$ increases in a geometric progression. The algorithm stops either if the sign changes or if it goes beyond the search boundaries, i.e., $2\pi$. Without loss of generality, we can assume that the search is conducted in the direction of increasing $\gamma$. Then the sum of the geometric progression should not exceed the upper bound, that is
\begin{equation}
    \frac{\varepsilon(h^N - 1)}{h -1} \leqslant 2\pi,
\end{equation}
where $N$ is the number of calls to the quantum computer. Solving this inequality with respect to $N$, we obtain
\begin{equation}\label{N_est}
    N  \leqslant \log \left(\frac{2\pi(h - 1)}{\varepsilon} + 1\right).
\end{equation}
From the description of the algorithm, the estimate for the initial step $\varepsilon$ is found. 
\begin{equation}\label{first_step}
    \varepsilon = \frac{\Delta_{\gamma}^{\text{upper}}}{d} = \frac{2\pi}{\nu_{\text{upper}}d} \sim \frac{2\pi}{Cdn^2}.
\end{equation}
Substituting (\ref{first_step}) into (\ref{N_est}), we obtain
\begin{equation}
    N \leqslant \log\left( (h - 1)Cdn^2 + 1 \right).
\end{equation}
Discarding $d$ and $h$ as fixed constants, we obtain an estimate $\BigO(\log (nC))$.

\end{document}